\documentclass[journal]{IEEEtran}
\usepackage{siunitx}
\usepackage{booktabs}
\usepackage[en-US]{datetime2}
\DTMsetdatestyle{iso}
\usepackage{cite}
\ifCLASSINFOpdf
\usepackage{subfig}
\usepackage{graphicx}
\graphicspath{{./figures/}}
\DeclareGraphicsExtensions{.pdf,.jpeg,.png}
\usepackage{amsmath}
\usepackage{array}
\usepackage{fixltx2e}
\usepackage{stfloats}
\usepackage{url}
\usepackage{orcidlink}
\begin{document}
\title{Minimized Data Traffic for Ultra-Precise Distributed Wireless Synchronization}
\IEEEaftertitletext{This work has been submitted to the IEEE for possible publication. Copyright may be transferred without notice, after which this version may no longer be accessible.}

\author{Sebastian~Klob\,\orcidlink{0009-0008-6399-6374}, 
Thomas~Maul\,\orcidlink{0009-0008-3295-2993}
and~Joerg~Robert\,\orcidlink{0000-0001-8478-0179},~\IEEEmembership{Senior Member,~IEEE} 

\thanks{Sebastian Klob is with Friedrich-Alexander Universität Erlangen-Nürnberg (FAU), Information Technology (Communication Electronics), Erlangen, Germany, e-mail: sebastian.klob@fau.de}
\thanks{Thomas Maul is with the Fraunhofer IIS, Nürnberg, Germany, e-mail: thomas.maul@iis.fraunhofer.de}
\thanks{Joerg Robert is with Friedrich-Alexander Universität Erlangen-Nürnberg (FAU), Information Technology (Communication Electronics), Erlangen, Germany, and with the Fraunhofer IIS, Nürnberg, Germany, e-mail: joerg.robert@ieee.org}
}

\maketitle

\begin{abstract}
In recent and future wireless communication networks, synchronization plays a crucial role, especially in the implementation of high-precision localization systems such as Time-Difference-of-Arrival (TDoA), which require ultra-precise timing. While there exist precise synchronization methods tailored to specific environments, Signals of Opportunity (SoO) offer a flexible and highly precise alternative. Recent research has demonstrated that a differential synchronization approach using SoO can achieve frequency synchronization with precision in the range of a few millihertz and time estimation with sub-nanosecond precision.
However, this method currently demands large data rates, often in the range of multiple megasamples per second (Msps), to be transmitted between base stations. 
Extending our previous frequency-domain approach, we additionally drop SoO segments in the time domain, derive joint closed-form bounds, and select the parameters that minimize the data rate under given precision constraints. 
The sample rate drops from 1.536 Msps to a few ksps with a shared clock, and by a factor of ten with free-running oscillators, while precision stays in the sub-ns/mHz and few-ns/mHz range, respectively.
Our findings are validated through both simulations and real-world measurements, confirming the feasibility and effectiveness of this approach. 
This extreme reduction in data rate makes the method highly suitable for current and future synchronization tasks with stringent performance requirements. 
\end{abstract}


\IEEEpeerreviewmaketitle

\section{Introduction}
\IEEEPARstart{I}{n} future wireless  networks, sub-ns synchronization will be an essential part.
With the emergence of upcoming 6G networks, multiple use-cases are going to emerge that need to be managed by the network: Smart City, Vehicle-to-Vehicle Communication, Industrial Internet of Things, or Integrated Sensing and Communication to name just a few~\cite{Zhang:2021:AnOverviewDSPforJSAC, Yang:2024:ISACTimeSync}.
Time synchronization is and will be essential for these networks.
While in 4G and 5G networks, the synchronization requirement was in the range of multiple 100\,ns, for future 6G ISAC networks this is not precise enough\cite{Wei:2023:JointClockSyncAndLocISAC}.
As network infrastructure continues to scale in complexity and node density, resilient time synchronization becomes critical, especially in the context of THz communication, edge computing, and Artificial Intelligence~\cite{Ahmed:2025:TimeSync6GResilient}.
Overall, one can state that although timing synchronization plays an essential role in already existing networks, the requirements on precision and flexibility will continue to rise in the future.
Therefore, a flexible, ultra-precise, and efficient synchronization method needs to be found.
Without this, misaligned timing, frequency, and phase errors will drastically decrease system performance~\cite{morelli-sync-technique}.
Current approaches in these settings are often situation-agnostic, require much resources and therefore are inefficient~\cite{Wang:2023:SyncIn6G}.
The Precision Time Protocol (PTP)~\cite{Mahmood:2014:PTP} or state-of-the-art synchronization modules like the u-blox NEO-F10-T\footnote{https://www.u-blox.com/en/product/neo-f10t-module \mbox{(Accessed: \today)}} do not reach the required precision.
Additionally, Global Navigation Satellite-based systems are not suitable for indoor scenarios.
Some methods require a Line-of-Sight (LOS) channel~\cite{Han:2025:DistributedISACSYNC}, whereas others require additional hardware~\cite{Alemdar:2021:RFClock}.
A promising alternative is presented in~\cite{Wei:2023:JointClockSyncAndLocISAC} with a joint clock synchronization and localization technique achieving a precision of 1.34\,ns, but only in simulations.

To summarize, in future networks that require localization and tracking with cm precision, synchronization in sub-ns range is a crucial task.
Due to phase noise and drift effects of the oscillators, this synchronization has to be done continuously.
The synchronization method of choice needs to be flexible and robust in different scenarios and under different propagation conditions.
In this paper, we build on the differential SoO-based synchronization approach of~\cite{Maul:2023:SyncAlgorithm} and address its main practical limitation: the large amount of synchronization data that has to be exchanged between the base stations. 

The main contributions of this paper are as follows: 
(i) We introduce a time-domain reduction scheme, in which only segments of the SoO are transmitted. 
We also derive closed-form theoretical bounds for time and frequency estimation.
(ii) We combine the time-domain scheme with our previous work from \cite{Klob:2024:Ipin24_freq_omission} and derive joint bounds and resulting sample rates
Based on these, we propose a constraint-based parameter selection that yields the minimum data rate for given precision requirements.
(iii) We validate the approach with real-world DAB measurements using low-cost base stations in two scenarios. 
With a shared reference clock, the sample rate is reduced from 1.536\,Msps to a few ksps at sub-ns time and sub-50\,mHz frequency precision. 
With free-running oscillators over 12\,h, a tenfold reduction keeps the median deviation from the full-data estimates at a few mHz and a few ns. 

We structure the remainder of this article as follows:
The next section presents the synchronization framework and Section~\ref{sec:fullsignal} recapitulates the theoretical bounds of the synchronization algorithm.
Section~\ref{sec:freq_omission} and Section~\ref{sec:time_omission} present two possibilities to significantly reduce the data rate of the approach.
After that, we combine both techniques in Section~\ref{sec:combination} and give real-world measurement results in Section~\ref{sec:measurements}.
Finally, Section~\ref{sec:conclusion} summarizes and concludes the paper.

\section{Wireless Synchronization Framework}
\label{sec:setup}
\begin{figure}
    \includegraphics[width=0.5\textwidth]{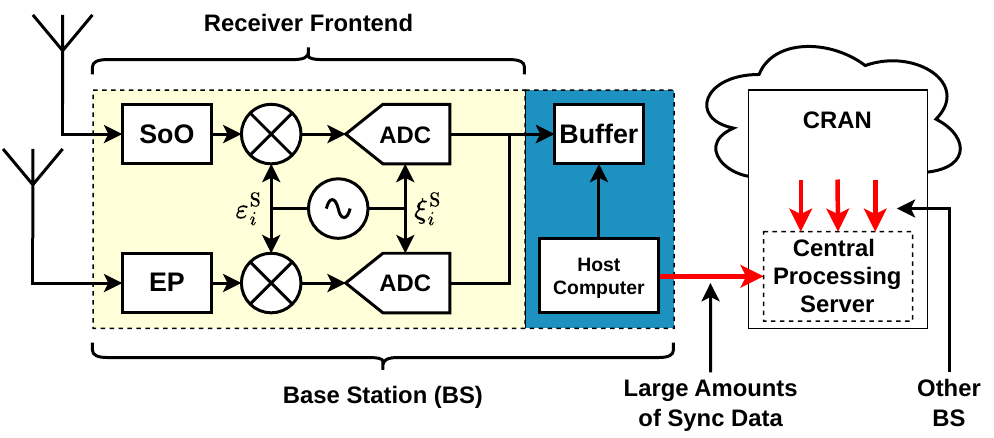}
    \caption{Overview of the complete framework. On the left, the base station with its two separate antennas and a shared oscillator is shown. The node buffers incoming data and transmits it over the CRAN to a central processing server.}
    \label{fig:network-setup}
\end{figure}

In our work, we assume a wireless network of an arbitrary number of base stations intended for a localization use case.
For 2D localization using Time-Difference-of-Arrival (TDoA), at least three base stations (BS) are needed, but in other cases, also outside of localization, the number of base stations can be arbitrary.
For a very detailed overview of the framework, we refer the reader to~\cite{Maul:2024:IoTTestbed}.
We illustrate a typical base station for a localization use case in Fig.~\ref{fig:network-setup}.
Each BS consists of two antennas.
One receives the signal from the endpoint (EP) and one the SoO, both of which are fed into the receiving Software Defined Radio (SDR) front end.
An important requirement on the SDR front end is that a single local oscillator (LO) feeds the frequency generation as well as the analog-to-digital converters of both receiving channels, so that synchronization by SoO is possible.
The radio front end is connected to a host computer that buffers the incoming data and transmits it over the Cloud Radio-Access-Network (CRAN) to a central server.
Publication~\cite{Maul:2024:IoTTestbed} describes the base stations in even more detail.

In order to understand the impact for us, let us take a look at the mathematical background in~\cite[Sec. 5.2]{Maul2026Contributions}.
For simplicity, let us assume that the propagation channels only add a delay, and the only disturbance is white Gaussian noise.
Mathematically, we can then express the signal from the end-point (EP) received at base station $i$ by:
\begin{equation}
\begin{split}
    r_i^{\mathrm{EP}}[n] ={}&
    s_{\mathrm{EP}}\left(
        nT(1+\xi_i^S) + \tau_i^{\mathrm{EP}} + \tau_i^S
    \right)\\
    &\times \exp\left(
        -j(2\pi\varepsilon_i^S nT + \phi_i^\mathrm{S})
    \right)
    + n_i^{\mathrm{EP}}[n]
\end{split}
\label{eq:EP}
\end{equation}
where $s_{\mathrm{EP}}$ is the transmitted signal of the end-point, $n$ is the sample index of the analog-to-digital converter (ADC), $T$ is the time between two samples of the ADC (i.e., the inverse of the sampling  rate $f_s$), and $n_i^{\mathrm{EP}}$ is the noise.
In case of TDoA, we would be interested in estimating the runtime of the signal between the EP and the BS, $\tau_i^\mathrm{EP}$.
The superscript $\mathrm{S}$ denotes the synchronization parameters of base
station~$i$, i.e., the offsets caused by its imperfect local oscillator: the time offset
$\tau_i^\mathrm{S}$, the sampling clock offset (SCO) $\xi_i^\mathrm{S}$, the carrier
frequency offset (CFO) $\varepsilon_i^\mathrm{S}$, and the phase offset
$\phi_i^\mathrm{S}$.
Unfortunately, due to phase noise, $\xi_i^S$ and $\varepsilon_i^S$ also change over time.
Therefore, also $\tau_i^{\mathrm{S}}$ changes over time.
Especially when using TDoA-based methods for localization in the network, $\xi_i^S$ and $\varepsilon_i^S$ have to be known and compensated continuously.

Therefore, the SoO comes into play.
Using similar assumptions as for the EP, we get:
\begin{equation}
\begin{split}
    r_i^{\mathrm{SoO}}[n] ={}&
    s_{\mathrm{SoO}}\left(
        nT(1+\xi_i^{\mathrm{SoO}})
        + \tau_i^{\mathrm{SoO}} + \tau_i^S
    \right)\\
    &\times \exp\left(
        -j(2\pi\varepsilon_i^{\mathrm{SoO}} nT
        + \phi_i^{\mathrm{SoO}})
    \right)
    + n_i^{\mathrm{SoO}}[n]
\end{split}
\label{eq:SoO}
\end{equation}
The signal $s_{\mathrm{SoO}}$ is our SoO that can be received by all BS.
Here, $\tau_i^\mathrm{SoO}$ is the propagation delay between the SoO transmitter and
base station~$i$, while $\xi_i^\mathrm{SoO}$, $\varepsilon_i^\mathrm{SoO}$, and
$\phi_i^\mathrm{SoO}$ are the oscillator offsets as observed on the SoO channel.
The propagation delay $\tau_i^{\mathrm{SoO}}$ is constant and can be calibrated.
Since both channels share the same local oscillator, they are linearly related to
the synchronization parameters $\xi_i^\mathrm{S}$, $\varepsilon_i^\mathrm{S}$, and
$\phi_i^\mathrm{S}$.
If we, for example, assume an identical sampling rate for the SoO and the EP ADC, we get $\xi_i^{\mathrm{SoO}} = \xi_i^S$.
The only remaining task is to estimate $\varepsilon_i^{\mathrm{SoO}}$ and $\tau_i^{\mathrm{S}}$ (caused by $\xi_i^{\mathrm{SoO}}$) that change over time, caused by the oscillator imperfections like phase noise or drift.
Practically, TDoA algorithms only require a relative, but not an absolute calibration.
Therefore, one BS in the network can act as the reference station, and all other stations calibrate against it.
This calibration step happens in the CRAN on a central processing server.
Publication~\cite[Sec. 5.2]{Maul2026Contributions} shows that the relative calibration can be achieved by correlating the $r_i^{\mathrm{SoO}}[n]$ of the different BSs against the received signal of the reference BS.
If the SoO has good signal properties, we can then precisely estimate the difference of the CFO $\Delta\varepsilon_i^{\mathrm{SoO}}$ and SCO $\Delta\xi_i^{\mathrm{SoO}}$ between the station $i$ and the reference station.

The authors of~\cite{Troger:2017:SoOComparison} highlight characteristics of good SoO.
Generally, all BS in an area have to be able to continuously receive the identical signal.
It has to offer a high reception level to minimize the effect of the noise $n_i^{\mathrm{SoO}}$ on the correlation result.
Further, it has to have a high bandwidth to ensure uncorrelated signal properties to achieve a sharp correlation peak.
Suitable candidates are Digital Audio Broadcasting~(DAB)~\cite{etsi:dab:standard}, Digital Video Broadcasting Terrestrial~(DVB-T)~\cite{etsi:dvbt:standard}, or cellular signals such as 5G.
In our work, we mainly use DAB as the SoO, because of its wide coverage in Europe and its simple structure.

Unfortunately, the correlation of the SoO requires the exchange of the SoO data in the network.
As an example, we can use the DAB signal.
It has a bandwidth of $B_\text{SoO} = 1.536\,\text{MHz}$.
Using complex sampling, we require a minimum sampling rate of $f_{s,\text{min}} \geq B_\text{SoO}$.
In the later measurements, we will use the SDR frontend SDRplay RSPduo\footnote{https://www.sdrplay.com/rspduo/ (Accessed: \today)} that offers a 14-bit ADC.
Assuming a 32-bit representation of the samples (i.e., two 16-bit short variables for the real and imaginary component) would then result in a data rate of around 50\,Mbps for each connected BS.
Such a high rate may only be acceptable for small-range applications.
Consequently, the goal is to significantly reduce this rate.

Quantization with fewer bits per sample would further reduce the data rate, but is intentionally left out here, as it is orthogonal to the proposed approach and can be combined with it.
We are aware that compression is another way of reducing the data load on the network.
While lossless compression will not affect the synchronization data itself, the gain in data rate will be limited.
Lossy compression would be another approach to achieve higher savings in data rate.
First investigations regarding lossy compression were done in~\cite{klob:2025:compression-soo}.
Whereas compression algorithms try to find redundancy in the data, we try to identify irrelevant parts of the data.
This means we look at the synchronization signal itself and drop parts of it, ideally without much loss in the synchronization precision itself.
This process is lossy by definition, but we will see that the losses can be tolerated.
Compression algorithms can be applied afterwards nevertheless.

\section{Parameter Estimation Precision for the Full Signal of Opportunity}
\label{sec:fullsignal}

To determine which signal components may be omitted without significantly degrading performance, we first recapitulate the fundamental concepts from~\cite{Maul:2023:SyncAlgorithm}, which details the underlying algorithm.
Leveraging the full synchronization data yields the highest possible precision when estimating the synchronization parameters $\hat{\tau}_i^{\mathrm{S}}$ (induced by $\xi_i^{\mathrm{SoO}}$) and $\hat{\varepsilon}_i^{\mathrm{SoO}}$.
For notational brevity, we denote $\hat{\tau}_i^{\mathrm{S}}$ as $\hat{\tau}$ and $\hat{\varepsilon}_i^{\mathrm{SoO}}$ as $\hat{\varepsilon}$ in the following.

The Modified Cramér-Rao Lower Bound (MCRB)~\cite{DAndrea:1994:MCRB_for_Sync} provides a theoretical benchmark for the maximum achievable precision in frequency and time synchronization.
This bound specifies the minimum variance for unbiased estimators, dependent on the underlying waveform and the symbol-energy-to-noise ratio $E_S/N_0$.
While initially derived for continuous PSK waveforms in~\cite{DAndrea:1994:MCRB_for_Sync}, it was later adapted for OFDM waveforms in~\cite{Troger:2017:SoOComparison} and~\cite{Maul:2023:SyncAlgorithm}.
These derivations typically assume two ideal conditions:
(i) all subcarriers within the OFDM signal are available for parameter estimation, and
(ii) every sample is utilized.

As noted in~\cite{Maul:2023:SyncAlgorithm} and~\cite{DAndrea:1994:MCRB_for_Sync}, practical algorithms that do not strictly satisfy these conditions might be expected to underperform relative to the bound.
However, empirical results indicate that this pessimistic assumption is not necessary; in practice, performance remains close to the bound.

In~\cite{Maul:2023:SyncAlgorithm}, the MCRB for frequency estimation in the differential synchronization approach is given by:

\begin{equation}
     \text{MCRB}(\hat{\varepsilon}) = \frac{3T}{2 \pi ^2 (LT)^3}\frac{N_0}{E_S}\,,
     \label{equ:mcrb:epsilon:full}
\end{equation}
where $E_S$ is the energy per sample, $N_0$ the  noise power spectral density, $T$ the sample duration, and $L$ is the number of observed samples.
Every sample is treated as a symbol in our case.
For a signal bandwidth $B_\mathrm{SoO}$, $E_S/N_0 $ relates to the in-band signal-to-noise ratio $\mathrm{SNR}_B$ via $E_S/N_0=\mathrm{SNR}_B\times \frac{B_\mathrm{SoO}}{f_s}$.
Defining the observation time as $T_\text{obs} = LT$, i.e., the duration of the SoO used for synchronization, it becomes evident that the estimation precision improves with longer observation times.
For instance, considering a DAB signal with a realistic $E_S/N_0 = 23\,\text{dB}$, a sampling rate of $2^{21}\,\mathrm{Hz}$ and $16\,384$ observed samples, the achievable standard deviation will be $\sigma_{\hat{\varepsilon}}\approx 0.028\,\text{Hz}$.

The bound for time offset estimation was similarly derived in~\cite{Maul:2023:SyncAlgorithm} and is expressed as:

\begin{equation}
    \text{MCRB}(\hat{\tau}) = \frac{3}{2\pi^2LB_\text{SoO}^2}\frac{N_0}{E_S}\,.
    \label{equ:mcrb:tau:full}
\end{equation}

This relation demonstrates that the precision of time offset estimation depends on the observation length and the square of the bandwidth ($B_\text{SoO}$).
Consequently, wideband OFDM signals offer a distinct advantage: higher bandwidth directly translates to higher estimation precision.
As an example, assuming a DAB signal with $B_\text{SoO}=1.536\,\text{MHz}$ and $E_S/N_0 = 23\,\text{dB}$ and $32\,768$ observed samples results in a standard deviation of $\sigma_{\hat{\tau}}\approx 100\,\text{ps}$.
Extensive simulation results corroborating these bounds for both cases are provided in~\cite{Maul:2023:SyncAlgorithm}.

Two key insights are relevant for the subsequent discussion:
First, precision of frequency estimation scales with the cube of the observation length ($T_\text{obs}^3$). This is particularly critical when considering the omission of SoO data, as reducing the observation window inherently degrades frequency precision.
Second, the precision of time estimation scales with the square of the bandwidth ($B_\text{SoO}^2$).

\section{Frequency Domain Reduction}
\label{sec:freq_omission}

The first approach to redundancy reduction we investigate is the selective omission of frequency components. 
While this technique was introduced and analyzed in~\cite{Klob:2024:Ipin24_freq_omission}, we provide a summary and extend the analysis. 
Since OFDM signals are preferred for synchronization due to their high bandwidth, we examine whether the full bandwidth is strictly necessary for precise parameter estimation.

As established in Section~\ref{sec:fullsignal} and (\ref{equ:mcrb:tau:full}), the precision of time estimation depends significantly on the spectral characteristics of the signal. 
In the referenced literature, a spectral coefficient $\Gamma$, which depends on the signal's spectral shape, influences the estimation bound. 
This coefficient is defined in~\cite[Eq.~(33)]{DAndrea:1994:MCRB_for_Sync} as:
\begin{equation}
    \Gamma = \frac{\int_{-\infty}^\infty T^2 f^2 |G(f)|^2 \, df}{\int_{-\infty}^\infty |G(f)|^2 \, df}\,,
    \label{eq:correctionFactor}
\end{equation}
where $f$ denotes the absolute frequency and $G(f)$ represents the signal spectrum. 
Equation~(\ref{eq:correctionFactor}) indicates that $\Gamma$ is primarily determined by the distribution of signal energy across the spectrum. 

\begin{figure}
\centering
	\includegraphics[width=0.45\textwidth]{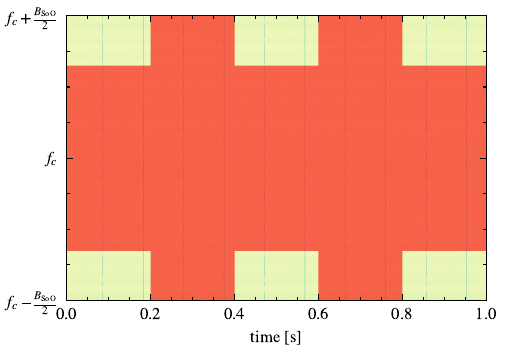}
	\caption{Exemplary spectrogram of a DAB signal highlighting the signal components that can be dropped (in red). The retained signal parts correspond to the outer bands at regular intervals (shown in light green). The vertical stripes devoid of signal energy correspond to the DAB null symbols, which mark the frame boundaries.}
    \label{fig:spectrum:freq-omission}
\end{figure}

Figure~\ref{fig:spectrum:freq-omission} illustrates a strategy for dropping signal components where the inner spectral parts are omitted, retaining only the outer bands at regular intervals. 
This approach is analogous to the structural difference between a solid rod and a hollow pipe: the pipe offers greater stability because the mass (or in this case, signal energy) is concentrated at the periphery. 
By retaining the outer spectral components, we maintain a higher effective moment of inertia for time estimation, whereas truncating these outer bands would lead to a significant quadratic loss in precision.

To minimize precision loss, we adopt the strategy of dropping the inner spectral parts, as demonstrated in~\cite{Klob:2024:Ipin24_freq_omission}.
Following~\cite{Klob:2024:Ipin24_freq_omission}, we define the bandwidth reduction factor $\rho_B$ as:
\begin{equation}
    \rho_B = \frac{B_{\text{drop}}}{B_{\text{SoO}}}\,,
\end{equation}
where $B_{\text{drop}}$ is the bandwidth omitted from synchronization processing, and $B_{\text{SoO}}$ denotes the total bandwidth of the SoO. 
A value of $\rho_B=0$ implies the use of the full bandwidth, whereas $\rho_B=1$ indicates complete omission of all frequencies.

We now examine the consequences of frequency domain reduction on frequency estimation ($\hat{\varepsilon}$) and time estimation ($\hat{\tau}$). 
In the following, we denote the parameters estimated under this frequency-domain reduction scheme with a subscript, e.g., $\breve{\varepsilon}$.

\subsection{Frequency Estimation Precision}

As can be inferred from~(\ref{equ:mcrb:epsilon:full}), the precision of frequency estimation is independent of the spectral characteristics of the signal. 
The sole factor influencing the estimation precision in this context is the reduction in signal energy resulting from the omission of frequency components. 
The reduced signal energy $E_{S,\breve{\varepsilon}}$ when applying frequency reduction is given by:
\begin{equation}
    E_{S,\breve{\varepsilon}} = (1-\rho_B) \times E_S 
    \label{equ:freqreduced-signal-energy}
\end{equation}

Consequently, the Modified Cramér-Rao Bound $\text{MCRB}_{\breve{\varepsilon}}(\hat{\varepsilon})$ for frequency estimation with reduced frequency components can be expressed as: 

\begin{equation}
     \text{MCRB}_{\breve{\varepsilon}}(\hat{\varepsilon}) = \frac{3T}{2 \pi ^2 (LT)^3(1-\rho_B)}\frac{N_0}{E_S}.
     \label{equ:omitF:estimateF}
\end{equation}

It is important to note that $E_S$ in~(\ref{equ:omitF:estimateF}) still denotes the signal energy of the full signal utilizing all frequencies.

To validate these theoretical results, we conduct simulations using two DAB signals, each of duration 3\,s. 
White Gaussian noise is added over the entire sampled band of width $f_s$ such that $E_S/N_0=26\,\mathrm{dB}$ per sample.
This value is realistic for real-world line-of-sight (LOS) scenarios. 
All simulations use a sampling rate of $f_s=2^{21}\,\mathrm{Hz}$, so that the number of observed samples always corresponds to powers of two.
The differential carrier frequency offset between the two SoO is set to 0\,Hz, and the relative time delay is set to $\Delta\tau_i^S=0$. 
Using the differential synchronization algorithm from~\cite{Maul:2023:SyncAlgorithm}, we evaluate the performance for various observation durations $T_\text{obs}$ across different frequency reduction factors $\rho_B$.

\begin{figure}
\includegraphics[width=0.5\textwidth]{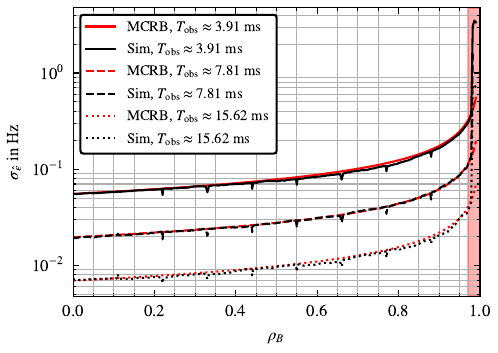}
	\caption{Frequency estimation precision (standard deviation) vs. the reduction factor $\rho_B$ for different observation durations $T_\text{obs}$. The red highlighted areas indicate the onset of spectral ambiguities at higher values of $\rho_B$, which degrade the synchronization performance.}
    \label{plot:mcrb:omitF:estimateF}
\end{figure}

Figure~\ref{plot:mcrb:omitF:estimateF} compares the theoretical bounds with the simulated results. In this and all subsequent figures, we plot $\sqrt{\text{MCRB}}$, which represents the standard deviation of the estimation error.

The results show a good alignment between theory and simulation up to $\rho_B \approx 0.95$. Beyond this threshold, the simulated performance degrades significantly (highlighted in red). This degradation is caused by the emergence of ambiguities in the correlation function when the inner spectral components are omitted, which complicates the peak detection required for synchronization. 
A detailed analysis of these ambiguities and potential mitigation strategies is provided in~\cite{Klob:2024:Ipin24_freq_omission}.

Overall, up to a reduction factor of $\rho_B \approx 0.9$, only minimal precision loss is observed in frequency estimation, while a substantial amount of data transmission capacity is preserved. 
A detailed analysis of the resulting gain in data rate is presented in Section~IV-C.

\subsection{Time Estimation Precision}

The primary factor determining the precision of time estimation is the signal bandwidth, characterized by the spectral coefficient $\Gamma$. 
In \cite{Klob:2024:Ipin24_freq_omission}, $\Gamma$ is calculated as:

\begin{align}
    \Gamma = \frac{1}{12} \frac{T^2 B_\text{SoO}^2 \left[1 - \rho_B^3\right]}{1-\rho_B}\,.
\end{align}

Combining $\Gamma$ with the reduced signal energy from (\ref{equ:freqreduced-signal-energy}), the Modified Cramér-Rao Bound $\text{MCRB}_{\breve{\varepsilon}}$ for time estimation can be formulated as:

\begin{align}
    \text{MCRB}_{\breve{\varepsilon}}(\hat{\tau})
    &=\frac{3}{2\pi^2 L B_\mathrm{SoO}^2 \left[1 - \rho_B^3\right]} \frac{N_0}{E_S}
    \label{equ:omitF:estimateT}\,.
\end{align}

This formulation indicates that small to moderate values of $\rho_B$ have only a minor impact on estimation precision, largely due to the cubic dependence on $\rho_B$ in the $\Gamma$ term.

\begin{figure}
	\includegraphics[width=0.5\textwidth]{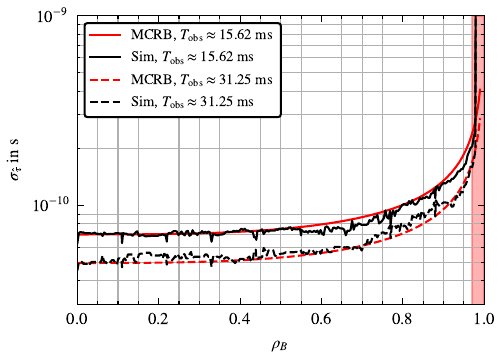}
	\caption{Time estimation precision (standard deviation) vs. the reduction factor $\rho_B$ for different observation durations. The red highlighted areas indicate the onset of ambiguities at high $\rho_B$ values, which degrade synchronization performance.}
    \label{plot:mcrb:omitF:estimateT}
\end{figure}

We validate these theoretical results through simulations using the same two DAB signals described in the previous section. 
However, in contrast to the frequency estimation scenario, we employed longer observation durations $T_\text{obs}$. 
Figure~\ref{plot:mcrb:omitF:estimateT} presents the theoretical bounds alongside the simulated results for time estimation under frequency reduction.

The simulation results closely match the theoretical predictions. 
While the ambiguities that degrade frequency estimation for $\rho_B \approx 0.9$ also affect time estimation, their impact is only observable at even higher values of $\rho_B$. 
This confirms that time estimation remains robust even when a significant portion of the spectrum is removed.

\subsection{Impact on Data Rate Reduction}

Finally, we analyze the impact of frequency reduction on the data rate. 
Implementing a frequency reduction factor $\rho_B$ directly reduces the number of samples that must be transmitted. The resulting reduced sampling rate $f_{s,\breve{\varepsilon}}$ is given by:

\begin{equation}
    f_{s,\breve{\varepsilon}} = f_{s,\text{min}} \times (1-\rho_B)
    \label{equ:reduced-sample-rate}
\end{equation}

As an example, we again consider a DAB signal with a reduction factor of $\rho_B = 0.8$. 
This yields a remaining sampling rate of $f_{s,\breve{\varepsilon}} \approx 0.307\,\text{Msps}$. 
Assuming a 32-bit precision as before, the resulting data rate per link is
$DR_{\breve{\varepsilon}} \approx 9.824\,\text{Mbps}$.

Based on the previously derived bounds, even with $\rho_B = 0.8$, the time estimation standard deviation remains around 0.1\,ns, and the frequency estimation standard deviation stays below 0.1\,Hz. 
These results demonstrate that this approach significantly reduces the required data rate while maintaining ultra-precise synchronization performance.


\section{Time Domain Reduction}
\label{sec:time_omission}

\begin{figure}
\centering
	\includegraphics[scale=0.78]{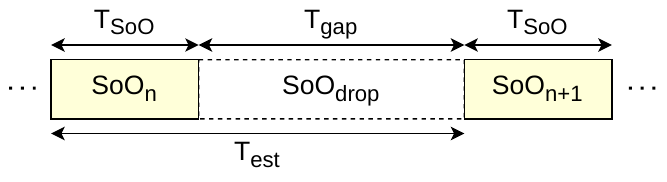}
	\caption{Time reduction model. Between two segments of SoO data of duration $T_\text{SoO}$, there is a gap of duration $T_\text{gap}$ that does not need to be transmitted.}
    \label{fig:time-reduction-model}
\end{figure}

This section investigates the case where parts of the signal are omitted in the time domain, while the full bandwidth is retained.
Figure~\ref{fig:time-reduction-model} illustrates this model.

In this model, $T_\text{SoO}$ defines the length of the transmitted SoO segments. 
The variable $T_\text{gap}$ denotes the duration of the signal portion that is omitted. 
$T_\text{est}$ defines the total time between the starts of two consecutive SoO segments.
In addition, the observation time $T_\mathrm{obs}$ can include multiple SoO segments as well as multiple gaps.

Using this model, we calculate the effect of time reduction on the theoretical estimation precision $\text{MCRB}_{\breve{\tau}}$ for both frequency and time estimation in the following sections. 
Similar to the frequency reduction case, we use the subscript $\breve{\tau}$ to denote the application of omitted time components.

\subsection{Frequency Estimation Precision}
The derivation of the bound follows the methodology described in \cite{korn:2025:bound}; therefore, only the final result is presented here.
Assuming SoO segments of equal duration, the Modified Cramér-Rao Bound (MCRB) for frequency estimation for exactly two segments is given by:

\begin{equation}
    \text{MCRB}_{\breve{\tau}}(\hat{\varepsilon}) = \frac{T}{4\pi^2 \left(\frac{1}{3}T_{\text{SoO}}^3 + T_{\text{SoO}}T_{\text{est}}^2\right)} \frac{N_0}{E_S}
    \label{equ:omitT:estimateF}
\end{equation}

From this equation, we observe that the estimation precision depends directly on both the duration of the transmitted SoO ($T_{\text{SoO}}$) and the duration of the gap ($T_{\text{gap}}$), since $T_{\text{est}} = T_{\text{SoO}} + T_{\text{gap}}$.
Consequently, increasing the gap between estimations improves the frequency estimation precision. 
This behavior is also analogous to the solid rod and hollow pipe example from before.

We validate these theoretical results via simulations, using the same setup as in Sec.~\ref{sec:freq_omission}.

\begin{figure}
	\includegraphics[width=0.5\textwidth]{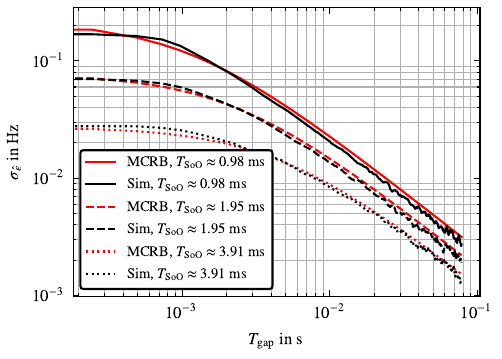}
	\caption{Frequency estimation bound and simulation results for different segment lengths with varying gap duration $T_{gap}$.}
    \label{plot:time-reduce-bound-freq}
\end{figure}

Figure~\ref{plot:time-reduce-bound-freq} demonstrates that the theoretical bounds and simulation results align, confirming that longer gaps lead to higher precision in frequency estimation.

\subsection{Time Estimation Precision}
Similar to the frequency reduction case, the time estimation bound primarily depends on the number of samples used for estimation. 
Omitting signal segments of duration $T_\text{gap}$ reduces the total number of samples available for time estimation. 
This reduction in observation time results in lower total signal energy compared to utilizing the full SoO duration. 
The factor by which the effective signal energy is reduced is given by:

\begin{equation}
    E_{S,\breve{\tau}} = E_S \times \frac{T_{\text{SoO}}}{T_{\text{SoO}}+T_{\text{gap}}}
\end{equation}

Consequently, the time estimation bound for time omission can be expressed as: 

\begin{equation}
    \text{MCRB}_{\breve{\tau}}(\hat{\tau}) = \frac{3(T_{\text{SoO}}+T_{\text{gap}})}{2\pi^2 L B_\text{SoO}^2 T_{\text{SoO}}} \frac{N_0}{E_S}
    \label{equ:MCRB:omitT:estimateT}
\end{equation}

\begin{figure}
	\includegraphics[width=0.5\textwidth]{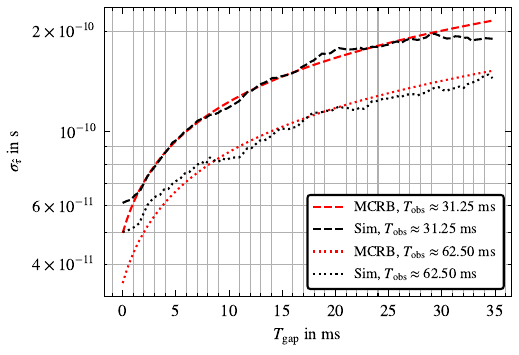}
	\caption{Time omission bound and simulation results for different observation lengths with varying amounts of dropped samples.}
    \label{plot:reduceT:estimateT}
\end{figure}

Note that in~\eqref{equ:MCRB:omitT:estimateT}, $E_S$ represents the signal energy when using the full SoO, and $L$ is the total number of observed samples over the interval $T_{\text{obs}}$, including dropped samples.
We validate these results with simulations, shown in Fig.~\ref{plot:reduceT:estimateT}, using the similar simulation data as before.
This time, we assumed a slightly less optimistic $\frac{E_S}{N_0}=23\,\mathrm{dB}$.

As expected, increasing $T_\text{gap}$ (i.e., omitting more SoO data) degrades the time estimation precision. 
However, as shown in the plot, even when omitting roughly 35\,ms of data, the time estimation precision remains within the range of 0.2\,ns.
\subsection{Impact on Data Rate Reduction}
Assuming the model in Fig.~\ref{fig:time-reduction-model}, where SoO segments of duration $T_{\text{SoO}}$ are separated by gaps of duration $T_{\text{gap}}$, the effective transmission sample rate is reduced to:

\begin{equation}
    f_{s,\breve{\tau}} = f_{s,\mathrm{min}} \times \frac{T_{\text{SoO}}}{T_{\text{SoO}}+T_{\text{gap}}}
\end{equation}

For example, considering a scenario with SoO blocks of 4096 samples and a gap of 16384 samples, a full sample rate of 1.536\,Msps results in a required effective sampling rate of 0.307\,Msps.


\section{Combination of Time and Frequency Reduction}
\label{sec:combination}
Now we look into the combination of time and frequency reduction to achieve an even lower data rate in the end.
This means we utilize the frequency reduction by applying a bandwidth reduction with factor $\rho_B$, and also skip some time domain samples by dropping samples of duration $T_{\text{gap}}$.
We denote the application of both reduction variants with a subscript $\breve{\varepsilon\tau}$.
First, we look at the frequency bound, then at the time estimation bound.
After that, we investigate potential savings in data rate in combination with losses in time and frequency estimation.

\subsection{Time and Frequency Bounds}
First, we look into the theoretical bound for frequency estimation, meaning we combine the results from (\ref{equ:omitF:estimateF}) and (\ref{equ:omitT:estimateF}) to get the combined bound:
\begin{equation}
    \text{MCRB}_{\breve{\varepsilon\tau}}(\hat{\varepsilon}) = \frac{T}{4\pi^2 (\frac{1}{3}T_{\mathrm{SoO}}^3+T_{\mathrm{SoO}}T_{\mathrm{est}}^2)(1-\rho_B)} \frac{N_0}{E_S}\,.
    \label{equ:combined_freq_bound}
\end{equation}
One can see that the bound is mainly influenced by $T_{\text{gap}}$, but also by the additional reduced signal energy caused by frequency reduction.
Now we formulate the time estimation bound by combining the results from (\ref{equ:omitF:estimateT}) and (\ref{equ:MCRB:omitT:estimateT}): 

\begin{equation}
    \text{MCRB}_{\breve{\varepsilon\tau}}(\hat{\tau}) = \frac{3(T_{\text{SoO}}+T_{\text{gap}})}{2\pi^2LB_{\text{SoO}}^2\times T_{\text{SoO}}\times[1-\rho_B^3]}\frac{N_0}{E_S}
    \label{equ:combined_time_bound}\,.
\end{equation}

One can see that the main contributing factor is the bandwidth reduction $\rho_B$.
A minor factor is the loss in energy caused by $T_{\text{gap}}$.
While the loss in estimation precision is one factor, our main motivation was the reduction in data load that we can achieve.
Therefore, we formulate the remaining sample rate when combining time and frequency reduction:

\begin{equation}
    f_{s,{\breve{\varepsilon\tau}}} = f_{s,\mathrm{min}} \times \frac{T_{\text{SoO}}}{T_{\text{SoO}}+T_{\text{gap}}}\times (1-\rho_B)
    \label{equ:DRgain_combined}\,
\end{equation}

Now, we illustrate the relation between the choosable parameters $\rho_B$ and $T_{\text{gap}}$, the remaining estimation precision with the $\text{MCRB}_{\breve{\varepsilon\tau}}$, and the remaining data rate.

\begin{figure}
	\includegraphics[width=0.5\textwidth]{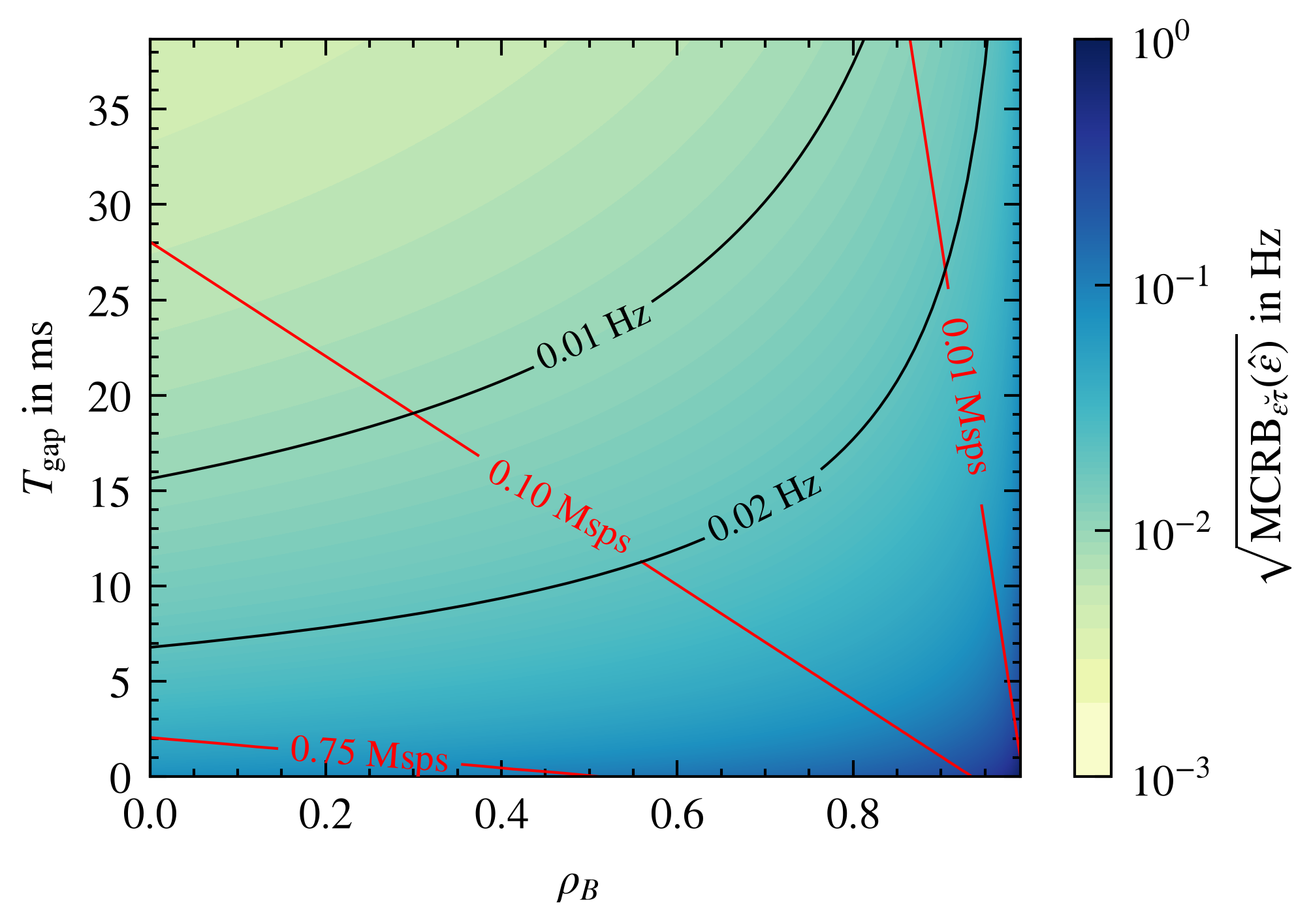}
	\caption{Precision of frequency estimation (colored axis) over $\rho_B$ and $T_{\text{gap}}$. According sample rates are shown as red contour lines. }
    \label{plot:mcrb_freq_reduce_both}
\end{figure}

Figure~\ref{plot:mcrb_freq_reduce_both} illustrates the remaining frequency estimation precision on the colorbar over $\rho_B$ and $T_{\text{gap}}$.
Isolines with a constant data rate are illustrated in red with their value written directly in the plot.
Exemplary isolines for high precisions of \{0.01~Hz;\,0.02~Hz\} are shown in black.
One can see in the plot that high savings in the data rate are possible while still being able to achieve a high precision in frequency estimation.
What is not shown in the plot but nevertheless relevant for the synchronization are the ambiguities for large values of $\rho_B$, that are neglected in the $\text{MCRB}_{\breve{\varepsilon\tau}}$.

\begin{figure}
	\includegraphics[width=0.5\textwidth]{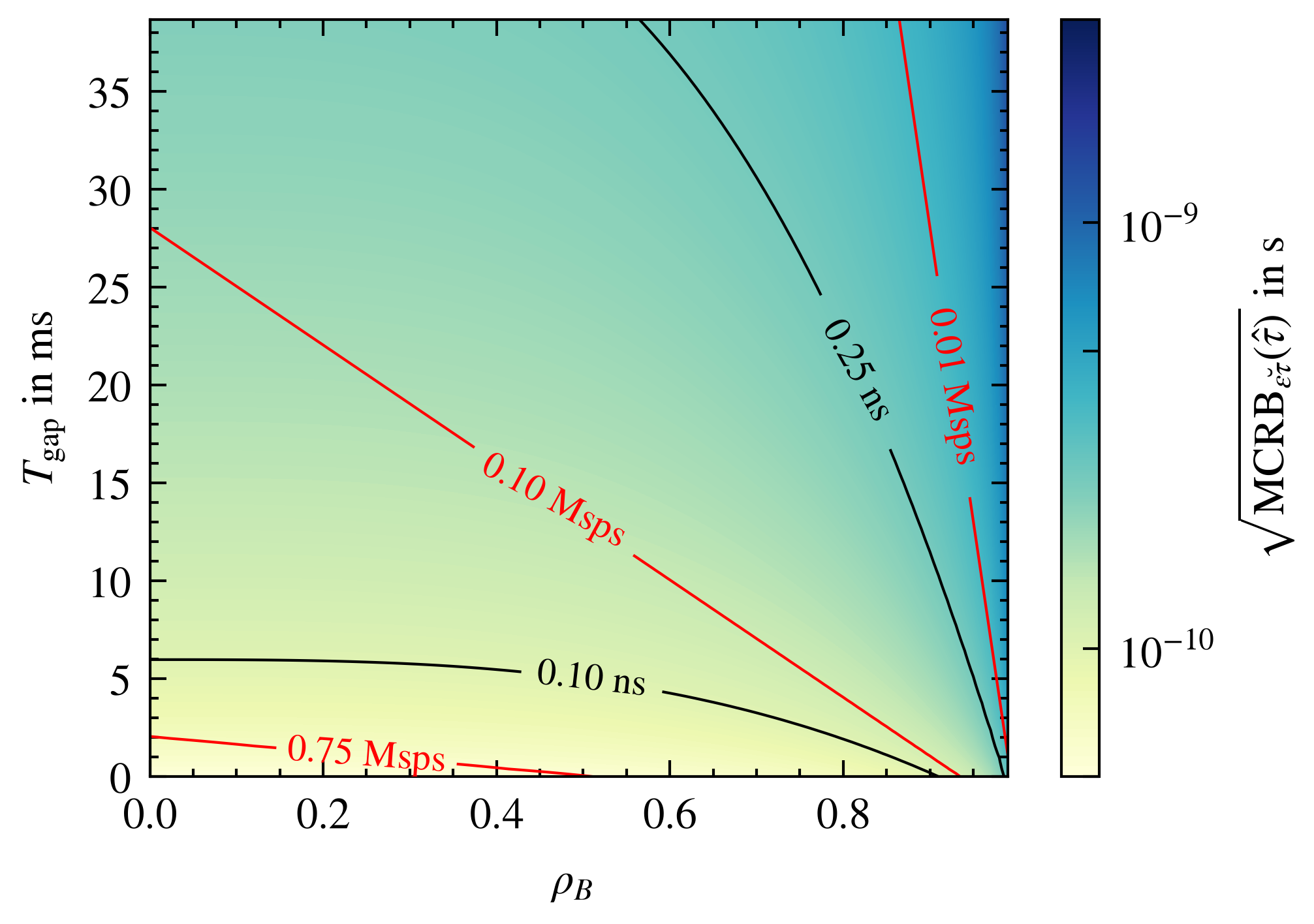}
	\caption{Precision of time estimation (colored axis) over $\rho_B$ and $T_{\text{gap}}$. According sample rates are shown as red contour lines.  }
    \label{plot:mcrb_time_reduce_both}
\end{figure}

The same plot but for time estimation is shown in Fig.~\ref{plot:mcrb_time_reduce_both}.

Here, the same contour lines are shown, red for the data rate and black for estimation precision.
One can see the influence of both parameters on the precision of the estimation.

The question arising from both plots is the following: 
Is there an optimum, where one can achieve (i) a minimal frequency estimation error, (ii) a minimal time estimation error, and (iii) a minimal sample rate?

\subsection{Optimization}
In order to answer this question, we formulate this as an optimization problem, where we have two parameters $\rho_B$ and $T_{\text{gap}}$, and three equations to minimize.
For ease of notation, we denote (\ref{equ:combined_freq_bound}) in the following as $f_{\hat{\varepsilon}}(\rho_B, T_{\mathrm{gap}})$, (\ref{equ:combined_time_bound}) as $f_{\hat{\tau}}(\rho_B, T_{\mathrm{gap}})$, and (\ref{equ:DRgain_combined}) as $f_{f_s}(\rho_B, T_{\mathrm{gap}})$.
The multi-objective optimization problem we have to solve can be formulated as:
\begin{equation}
    \min_{\rho_B,\,T_{\mathrm{gap}}} (f_{\hat{\varepsilon}}(\rho_B, T_{\mathrm{gap}}), f_{\hat{\tau}}(\rho_B, T_{\mathrm{gap}}), f_{f_s}(\rho_B, T_{\mathrm{gap}}))\,.
\end{equation}

The three objectives in (19) are conflicting: increasing $\rho_B$ reduces the data rate but degrades both the frequency and the time precision, whereas increasing $T_\mathrm{gap}$ reduces the data rate and improves the frequency precision at the cost of time precision. 
Consequently, no single parameter set minimizes all objectives simultaneously. 
Instead, there is a set of Pareto-optimal solutions, i.e., solutions for which no objective can be improved without degrading at least one other.
Such problems are commonly solved with multi-objective evolutionary algorithms such as NSGA-II~\cite{Deb:2002:NSGA-II}. 
In our case, however, only two parameters are involved and all objectives are available in closed form, so a simpler
constraint-based approach is sufficient.

Before applying a complex sorting algorithm, the problem can be further simplified by introducing constraints on the set of admissible solutions. 
In practical scenarios, the required precision in time and frequency estimation is typically defined by the specific application context. 
Accordingly, we impose a condition on the estimation performance, requiring that both time and frequency estimates achieve a precision better than a predefined threshold:
\begin{equation}
    \sigma_{\hat{\tau}} \leq \sigma_{\hat{\tau},\text{max}}, \qquad
    \sigma_{\hat{\varepsilon}} \leq \sigma_{\hat{\varepsilon},\text{max}}.
\end{equation}

Then, we try to find the solution with the minimum data rate. 
An additional constraint can be imposed by requiring that $\rho_B$ be bounded by a predefined threshold in order to mitigate ambiguities.

We illustrate this optimization now for an exemplary set of parameters.
We choose $\frac{E_S}{N_0}=23\,\text{dB}$, $T_\text{SoO}\approx 3.91\,\text{ms}$, and the observation length for time estimation to $T_\text{obs}\approx 62.5\,\text{ms}$.
We vary the parameters $0\leq \rho_B \leq 1$ and $0\leq T_{\text{gap}}\leq 40\,\text{ms}$ and then plot all points in the solution space, where the X-axis represents the frequency estimation precision, the Y-axis represents the time estimation, and the color bar shows the sample rate normalized to the sample rate using full synchronization data.
We arbitrarily set the optimization constraints to $\sigma_{\hat{\tau}} \leq 0.4\,\text{ns}$ and $\sigma_{\hat{\varepsilon}} \leq 0.01\,\text{Hz}$, respectively.

\begin{figure}
	\includegraphics[width=0.5\textwidth]{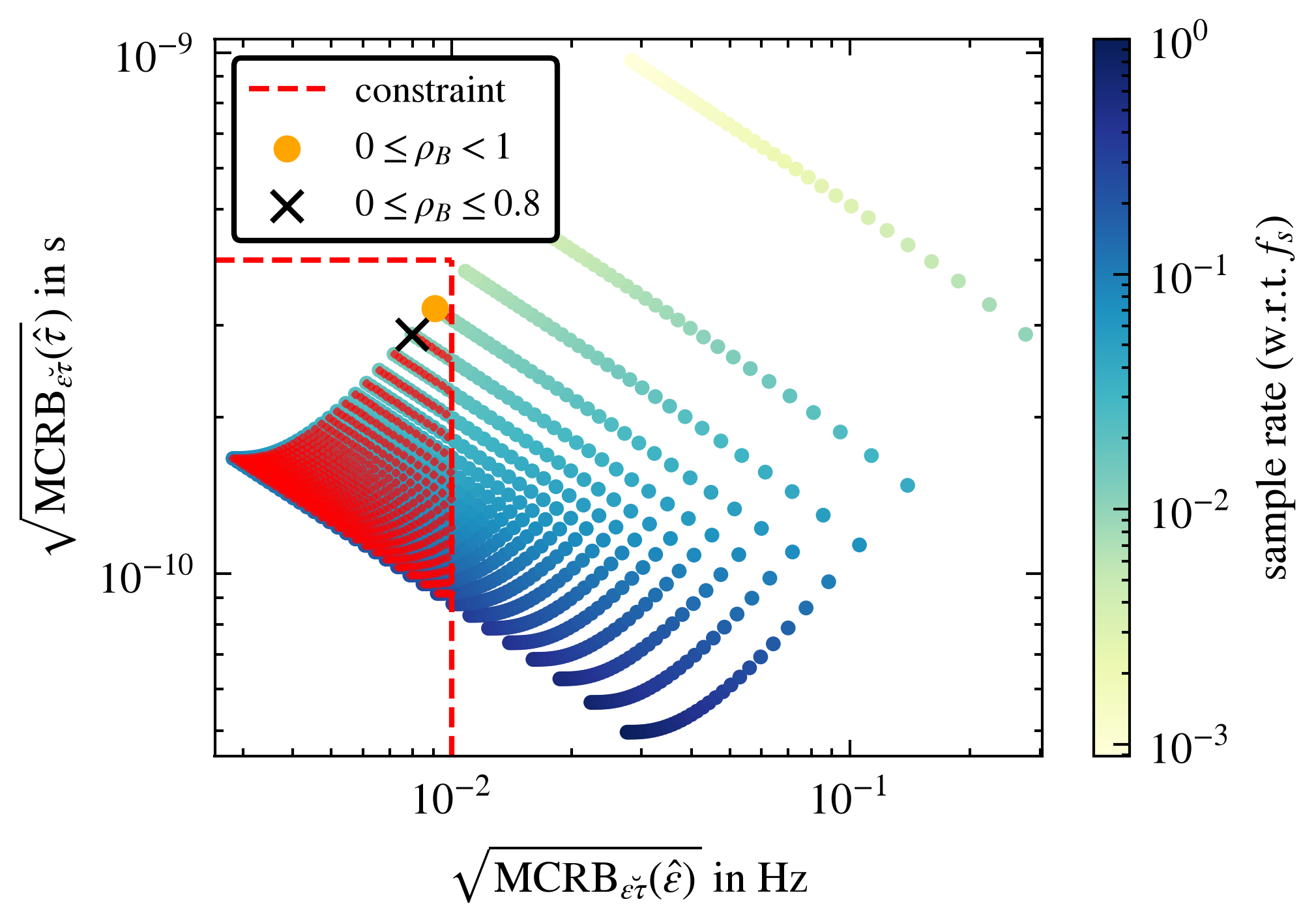}
	\caption{All possible combinations for $\rho_B$ and $T_{\text{gap}}$ with their corresponding remaining data rate. The dashed red lines show the arbitrarily chosen constraints and all red dots the combinations fulfilling those constraints. The orange dot illustrates the one with minimized data rate, the black cross bounds $\rho_B\leq0.8$.}
    \label{plot:optimization}
\end{figure}

The results are shown in Fig.~\ref{plot:optimization}.
The red lines indicate the constraints and the red marked points indicate all possible solutions that are fulfilling the constraints. 
From the remaining points, we then choose the one with the minimal data rate, which is marked as an orange dot. 
Evaluating the input parameters, this point would utilize $\rho_B=0.91$ and $T_{\text{gap}}= 40\,\text{ms}$.
The remaining sample rate will arrive at $f_{s,\breve{\varepsilon\tau}} = f_{s,\mathrm{min}}\times 0.008$.
With a sample rate of $1.536\,\mathrm{MHz}$, this would result in a remaining sample rate of 12.28\,ksps.
Assuming again 32-bit representation for one complex sample, the resulting data rate will be roughly $\mathrm{DR}\approx 393\,\mathrm{kbps}.$
Using this approach, one can find an optimal solution for a given synchronization problem, where one can define constraints suitable for the intended application.

\section{Real World Measurements}
\label{sec:measurements}
As a final step, we validate the theoretical and simulation results from the previous sections using real-world measurements to confirm that our algorithm is also effective with real SoO data.

\subsection{Precision Validation with Shared Oscillators}
\begin{figure}
    \centering
	\includegraphics[width=0.45\textwidth]{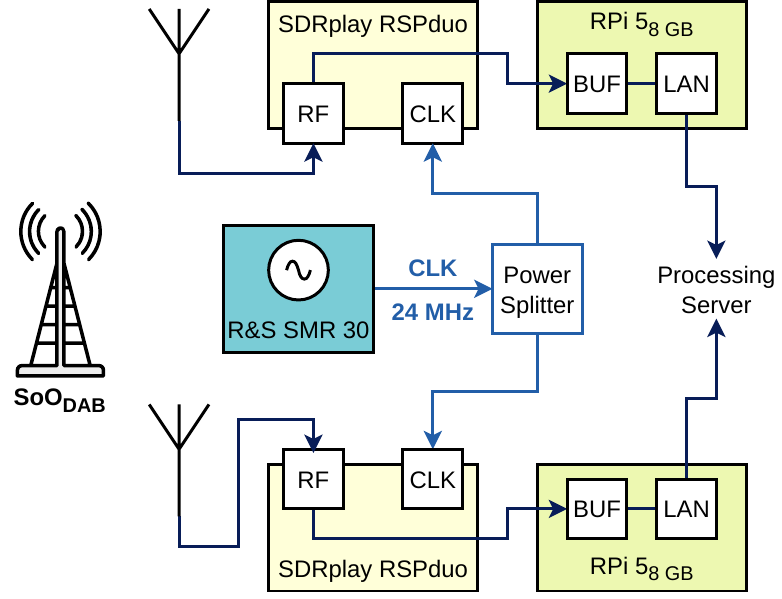}
	\caption{Measurement setup with external reference clock.}
    \label{fig:measurement_setup}
\end{figure}

The measurement setup is illustrated in Fig.~\ref{fig:measurement_setup}.
A similar city-wide deployment was described in~\cite{Maul:2024:IoTTestbed}.
As in our simulations, we used the DAB signal as the SoO.
The DAB station is located in Erlangen-Tennenlohe, Germany, at our research chair, and transmits its signal at channel 6A at 181.936\,MHz.
One receive antenna was placed with direct Line-of-Sight (LOS) to the DAB station on the roof of the Fraunhofer IIS building to avoid multipath effects.
The other antenna was located inside the building, without LOS, to simulate a more realistic scenario, such as an industrial hall.
We emphasize that this setup is highly controlled and provides relatively ideal conditions, serving as a reproducible baseline to confirm the feasibility of this approach.

Both antennas were connected to their respective base stations, each consisting of an SDRplay RSPduo and a Raspberry Pi 5 Model B with 8\,GB of RAM\footnote{https://www.raspberrypi.com/products/raspberry-pi-5/ \mbox{(Accessed: \today)}}.
This setup represents a low-cost base station configuration.
Both base stations were connected via LAN to a central server collecting the measurement data.
To ensure accurate reference data, we used an external reference clock from a Rohde\&Schwarz SMR 30 signal generator, which synchronized both SDRplay devices via hardware.
This allowed us to test our software reliably and verify the correctness of our results.
The sampling rate was chosen to $f_s=2^{21}\,\mathrm{Hz}$ as well.
During the measurement process, we collected 641 data packets of one second duration over a period of 32 minutes.
The in-band SNR was estimated from the power spectrum as the ratio between the signal plateau and the noise floor.
For the antenna outside this yields approximately $45\,\text{dB}$, while the antenna inside had an SNR of approximately $30\,\text{dB}$.
With $f_s=2^{21}\,\mathrm{Hz}$, this corresponds to slightly lower $E_S/N_0$.
Both antennas achieve this high SNR due to their proximity to the transmitter.

For the evaluation, we varied the parameters $\rho_B \in [0, 1[$ and $T_\text{gap} \in [0, 40]\,\text{ms}$.
We used $T_\text{SoO} \approx 3.91\,\text{ms}$ and set the observation time for time estimation to $T_\text{obs} \approx 62.5\,\text{ms}$.
We analyzed all SoO data packets and averaged the results.
\begin{figure}
	\includegraphics[width=0.5\textwidth]{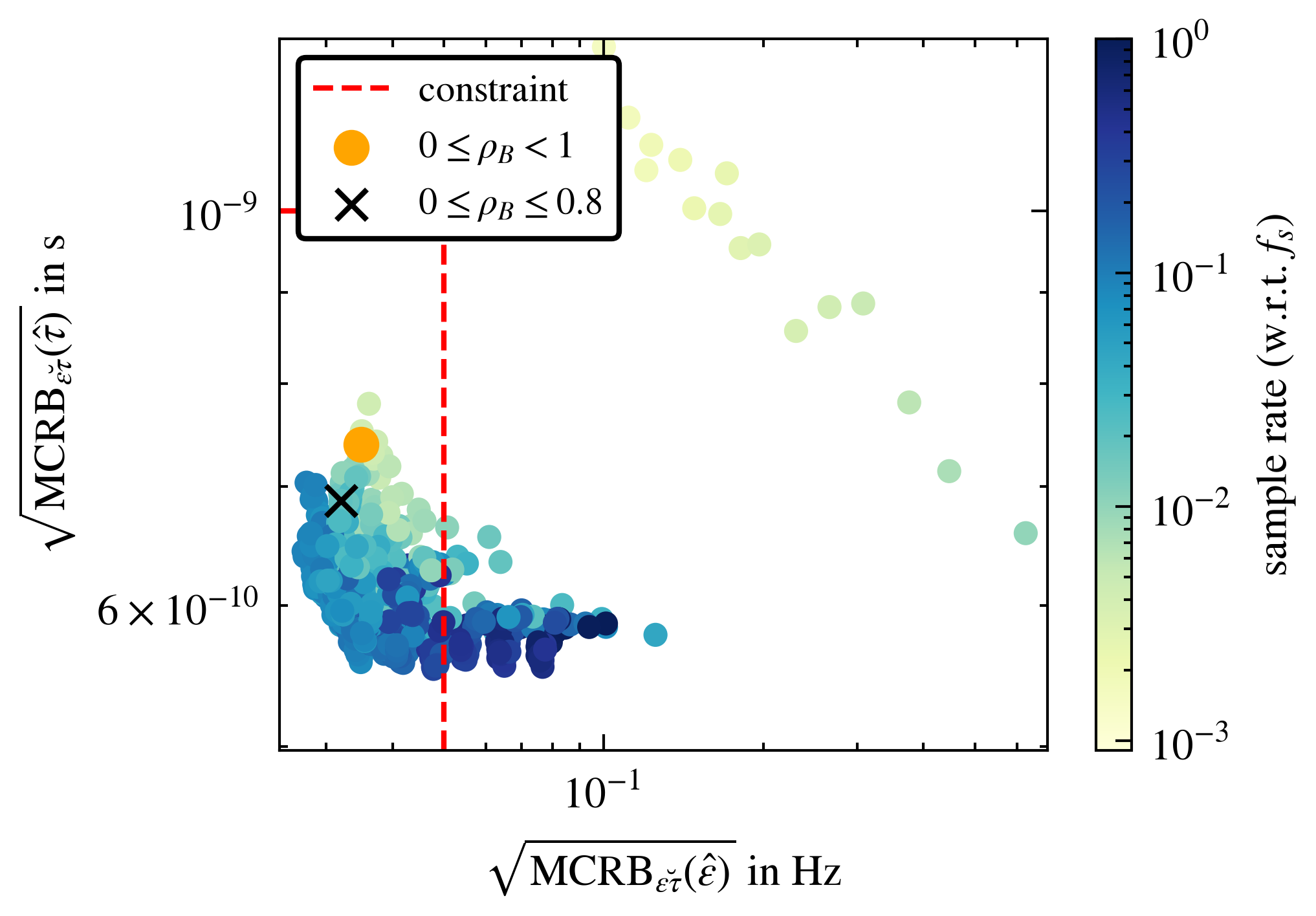}
	\caption{Measurement results using real-world SoO data. We vary $\rho_B$ and $T_{\text{gap}}$, and find the optimal solution under arbitrary constraints. In real-world data, we also achieve a frequency precision below 0.05\,Hz and a time precision below 1\,ns.}
    \label{fig:measurement_results}
\end{figure}
Figure~\ref{fig:measurement_results} shows the results.
The outliers on the top-right of the plot are due to ambiguities occurring at very high values of $\rho_B$.
We selected arbitrary target values for time and frequency precision of $\sigma_{\hat{\tau}} \leq 1\,\text{ns}$ and $\sigma_{\hat{\varepsilon}} \leq 0.05\,\text{Hz}$, respectively.
Most of the data points are well below the desired 1\,ns and 0.05\,Hz thresholds.
We identified two optimal parameter sets:
(i) The orange dot marks the point with the minimal data rate, where $0 \leq \rho_B < 1$, leading to increased ambiguities.
(ii) The black cross marks the point with a slightly higher data rate, where $0 \leq\rho_B \leq 0.8$, reducing ambiguity effects.
The corresponding parameter sets and results are summarized in Table~\ref{tab:real_meas_results}.

\begin{table}
    \centering
    \caption{Optimal parameter sets from real-world SoO data for two constraints on $\rho_B$. $f_s$ is based on critical sampling.}
    \begin{tabular}{cccccc}
        Constraint &
        $\sigma_{\hat{\varepsilon}}\,[\text{Hz}]$
        & $\sigma_{\hat{\tau}}\,[\text{ns}]$
        & $\rho_B$
        & $T_\text{gap}\,[\text{s}]$
        & $f_{s,\breve{\varepsilon\tau}}\,[\text{Msps}]$ \\
        \hline
        Full Data
        & 0.1 
        & $0.5862 $
        & - 
        & - 
        & 1.536 \\
        $0 \leq \rho_B < 1$
        & 0.0349 
        & $0.739$
        & 0.955 
        & 0.039 
        & 0.0063 \\
        $0 \leq\rho_B \leq 0.8$
        & 0.031  
        & $0.687$
        & 0.785 
        & 0.039 
        & 0.03 \\
        \hline
    \end{tabular}
    \label{tab:real_meas_results}
\end{table}

The synchronization results show a frequency precision of a few tens of mHz and a time precision below the required 1\,ns.
These results are achieved even though the number of samples needed for transmitting synchronization data is reduced from 1.536\,Msps to just a few ksps, depending on the chosen parameters.
Assuming 32-bit precision and the DAB signal, the remaining data rates are
$DR_{\breve{\varepsilon\tau},0 \leq\rho_B < 1} = 0.2016\,\text{Mbps}$ and $DR_{\breve{\varepsilon\tau},0 \leq\rho_B \leq 0.8} = 0.96\,\text{Mbps}$, respectively.
With these results, we demonstrate that the proposed approach is also feasible in real-world scenarios, making this synchronization method ideal for future networks.

It is important to note that the presented results are only representative of one specific set of parameters.
While $\rho_B$ is bounded between 0 and 1, the values of $T_\text{gap}$, $T_\text{SoO}$, and $T_\text{obs}$ can be arbitrarily chosen, offering a wide range of possibilities for balancing precision and data rate.
Using the derived bounds and results, one can define synchronization requirements and compute the ideal parameters for a specific setup.
Moreover, adaptive approaches are also possible and will be explored in future work.

\subsection{Validation with Free Running Oscillators}
The last paragraph demonstrated that in a bound setup, the data efficient algorithm reaches precise results.
However, an open question remains, if the algorithm is still able to estimate the correct offset values $\varepsilon^S$ and $\tau^S$.
For this, we evaluate 1882 data packets from our framework located in Ilmenau, Germany, that is described in \cite{Maul:2024:IoTTestbed}. 
They were recorded over a duration of 12\,h\,20\,min.
Publication~\cite[Sec. 7.4]{Maul2026Contributions} shows that the full data algorithm is able to achieve synchronization precise enough to enable TDoA localization.
Therefore, we use the synchronization results from the full algorithm as our ground truth and analyse the loss with our data reduced approach.

\begin{table}[t]
  \centering
  \caption{Parameter sets and results for real-world SoO data with
           free-running oscillators. Deviations are given between reduced and full-data estimates after outlier removal ($|\Delta\hat{\varepsilon}| > 0.1\,\mathrm{Hz}$, $|\Delta\hat{\tau}| > 1\,\mu\mathrm{s}$). $f_s$ is given for critical sampling, the data rate for $32\,\mathrm{bit}$ per sample.}
  \label{tab:freerun_results}
  \begin{tabular}{llccc}
    \toprule
    & & Conservative & Balanced & Aggressive \\
    \midrule
    \multicolumn{5}{l}{\emph{Parameters}} \\
    \quad $T_\mathrm{SoO}$ & [ms]   & 3.91  & 7.81  & 3.91  \\
    \quad $T_\mathrm{gap}$ & [ms]   & 1.95  & 3.91  & 3.91  \\
    \quad $\rho_B$         &        & 0.6   & 0.8   & 0.8   \\
    \quad $f_s$            & [ksps] & 409.6 & 204.8 & 153.6 \\
    \quad Data rate        & [Mbps] & 13.11 & 6.55  & 4.92  \\
    \midrule
    \multicolumn{5}{l}{\emph{Frequency deviation} $\Delta\hat{\varepsilon}$} \\
    \quad Outliers                           & [\%]  & 0.5  & 2.9  & 11.8 \\
    \quad Median $|\Delta\hat{\varepsilon}|$ & [mHz] & 3.1  & 4.6  & 5.9  \\
    \quad P95 $|\Delta\hat{\varepsilon}|$    & [mHz] & 10.1 & 18.1 & 20.8 \\
    \quad $\sigma_{\Delta\hat{\varepsilon}}$ & [mHz] & 5.5  & 10.6 & 7.5  \\
    \midrule
    \multicolumn{5}{l}{\emph{Time deviation} $\Delta\hat{\tau}$} \\
    \quad Outliers                    & [\%] & 0.1  & 0.2  & 5.3  \\
    \quad Median $|\Delta\hat{\tau}|$ & [ns] & 1.81 & 4.50 & 4.94 \\
    \quad P95 $|\Delta\hat{\tau}|$    & [ns] & 5.99 & 16.8 & 422  \\
    \quad $\sigma_{\Delta\hat{\tau}}$ & [ns] & 17.9 & 8.52 & 107  \\
    \bottomrule
  \end{tabular}
\end{table}

Table~\ref{tab:freerun_results} summarizes the selected parameter sets and the resulting deviations from the full-data estimates.
The columns are ordered by the strength of the data reduction.
Estimates deviating by more than \SI{0.1}{Hz} or \SI{1}{\micro s} were classified as outliers and excluded. 
In a continuously operating synchronization system, such outliers
can be detected reliably, since the time and frequency offsets of the oscillators change only slowly over consecutive estimates.
With the conservative setting, the data rate is reduced from
\SI{49.2}{Mbps} to \SI{13.11}{Mbps}. 
Outliers are rare ($\leq 0.5\,\%$), and the 95th percentiles of the deviation remain at about \SI{10}{mHz} and \SI{6}{ns}. 
The balanced setting halves the data rate again to
\SI{6.55}{Mbps}, while the deviations increase only slightly. 
The aggressive setting reduces the data rate to \SI{4.92}{Mbps}, i.e., by a factor of 10 compared to the full data, but considerably increases the outlier rate to \SI{11.8}{\%} for frequency and \SI{5.3}{\%} for time estimation. 
While the median deviations remain in the range of a few mHz
and ns, the 95th percentile of the time deviation rises to \SI{422}{ns}.
This is caused by occasional peak estimation errors of about one sample, which fall below the outlier threshold. 
In summary, the proposed data reduction also performs well with free-running oscillators. 
Despite the lower SNR and the time-varying channel, moderate reduction settings retain a precision in the mHz and ns range, while more aggressive settings mainly increase the outlier rate. 

\section{Conclusion}
\label{sec:conclusion}
In this article, we presented an efficient time- and frequency synchronization method that meets the demands of future wireless communication and sensor networks.
We introduced a differential synchronization approach that utilizes Signals of Opportunity (SoO) to synchronize multiple base stations within a network.
To reduce the data rate required for distributing synchronization information, we derived theoretical bounds for frequency and time estimation when reducing the frequency and time components of the SoO.
Our simulation results confirm that these bounds are achievable.
Combining time and frequency reduction significantly increases the number of possible parameter combinations, making an optimization strategy necessary.
We proposed a straightforward optimization method based on boundary conditions defined by the specific setup, selecting the parameter set that yields the lowest data rate.
Using this approach, it is possible to reduce the sample rate from 1.536\,Msps down to the range of a few ksps.
To validate our theoretical and simulation results, we conducted real-world measurements, demonstrating that the proposed method is also feasible in practical scenarios.
In a real-world setup with shared oscillators, a significant reduction in data rate can be achieved while maintaining a frequency synchronization precision of a few tens of mHz and a time synchronization precision in the range of a few hundred picoseconds.
An additional measurement with free-running oscillators and
lower SNR confirmed that the reduction remains robust under realistic conditions: the reduced estimates deviated from the full-data estimates by median of only a few mHz and a few ns.

Future work in this field will explore the integration of compression techniques alongside omission to further reduce the required data rate, as well as the use of neural networks for improved performance.
Another important aspect will be the implementation of accurate peak detection and tracking, where first investigations showed promising results.
Overall, our approach shows great potential in meeting the synchronization requirements of future communication networks.

\ifCLASSOPTIONcaptionsoff
  \newpage
\fi
\bibliographystyle{IEEEtran}
\bibliography{bibtex/references}

\begin{IEEEbiography}[{\includegraphics[width=1in,height=1.25in,clip,keepaspectratio]{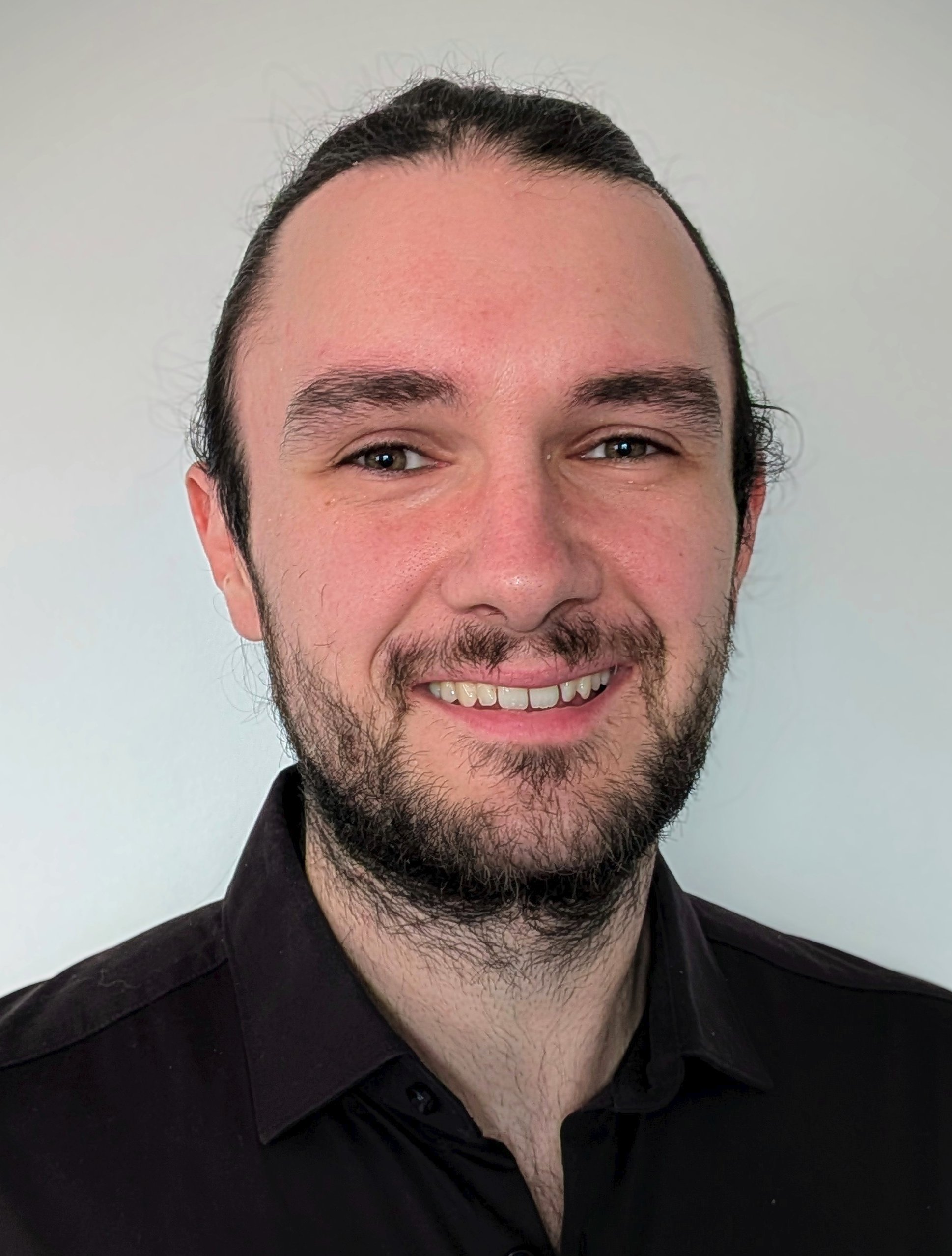}}]{Sebastian Klob} received the B.Sc. and M.Sc. degrees in Electrical Engineering from Friedrich-Alexander-University (FAU) Erlangen-Nuremberg in 2019 and 2021, respectively. Afterwards, he started a doctorate at the LIKE Chair at Friedrich-Alexander-Universität Erlangen-Nürnberg, where he conducts research on ultra-efficient and ultra-precise synchronization with Signals of Opportunity. 
\end{IEEEbiography}

\begin{IEEEbiography}[{\includegraphics[width=1in,height=1.25in,clip,keepaspectratio]{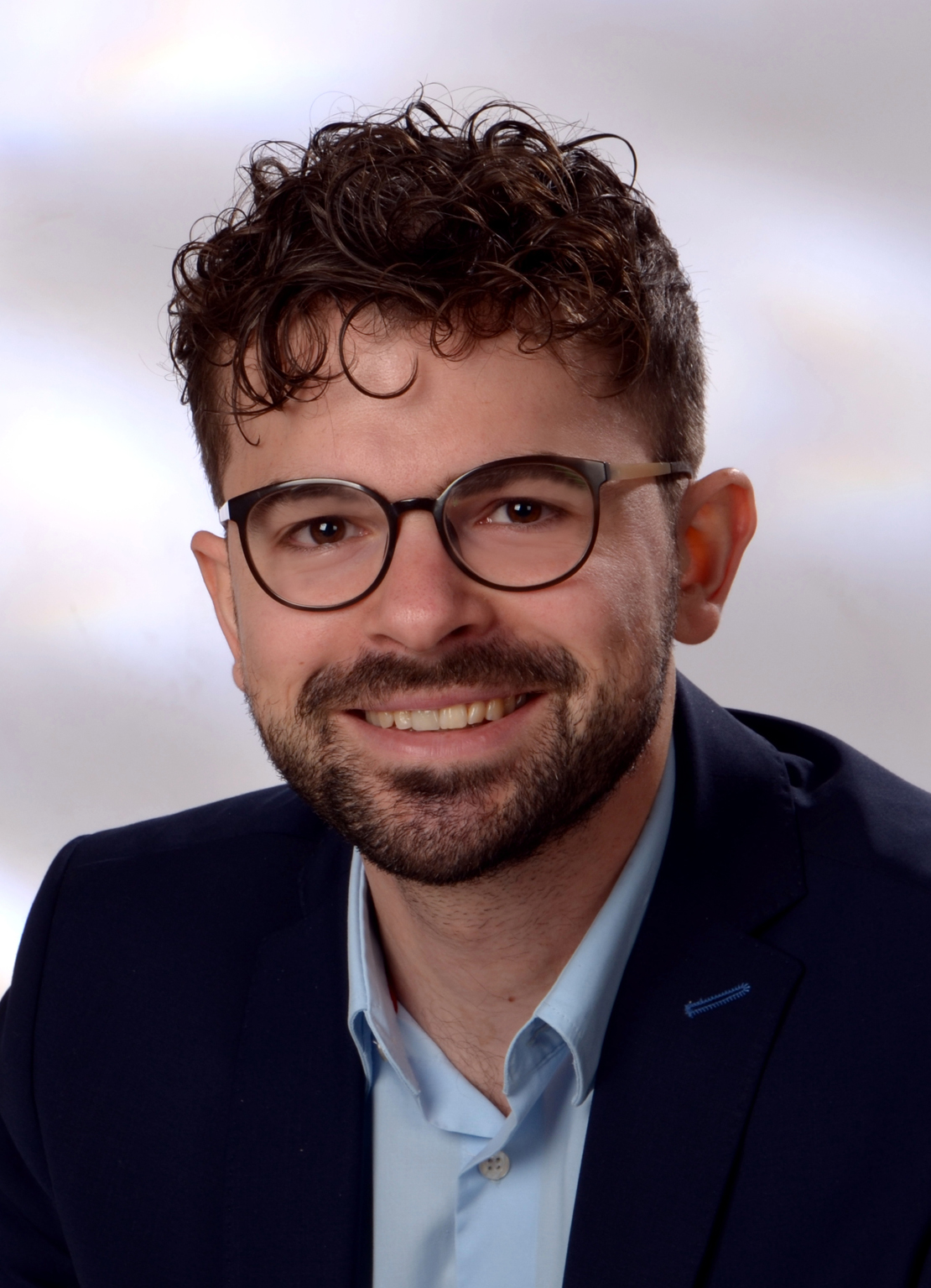}}]{Thomas Maul} 
received the B.Sc and M.Sc degrees in electrical engineering and information technology from Friedrich-Alexander-University Erlangen-Nuremberg, Erlangen, Germany, in 2019 and 2021, respectively. From 2021 to 2025 he was part of the Dependable Machine-to-Machine Communication research group at TU Ilmenau. 
In 2026, he completed his PhD at Friedrich-Alexander-Universität Erlangen-Nürnberg on the topic of TDoA-based localization in Low Power Wide Area Networks (LPWAN).
\\Currently, he is a Researcher with the Fraunhofer Institute for Integrated Circuits IIS, Nuremberg.
\end{IEEEbiography}

\begin{IEEEbiography}[{\includegraphics[width=1in,height=1.25in,clip,keepaspectratio]{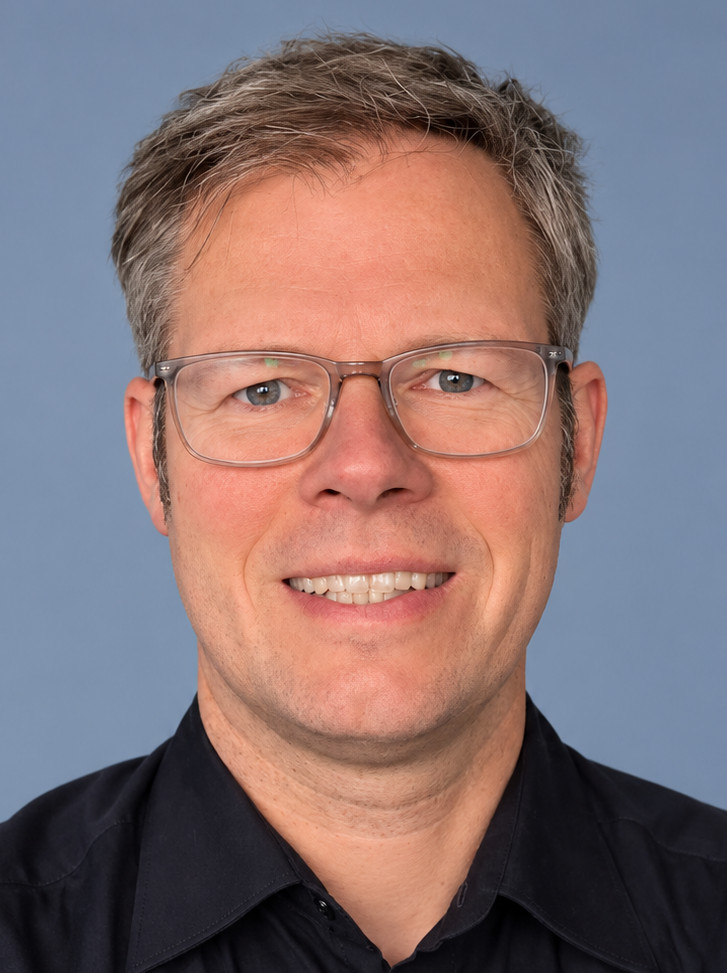}}]{Joerg Robert}
 studied Electrical Engineering and Information Technology at TU Ilmenau and TU Braunschweig, Germany. 
 From 2006 to 2012, he conducted research on digital television at the Institute of Communications Engineering at TU Braunschweig. 
 In 2013, he completed his PhD at TU Braunschweig on the topic of Terrestrial TV Broadcast using Multi-Antenna Systems. 
 In 2012, he joined the LIKE Chair at Friedrich-Alexander-Universität Erlangen-Nürnberg, Germany, where he pursued research on Low Power Wide Area Networks (LPWAN). 
 From 2021 to 2024, he served as a full professor at Technische Universität Ilmenau, Germany. 
 Since 2025, he is a full professor specializing in localization systems at the LIKE Chair at Friedrich-Alexander-Universität Erlangen-Nürnberg. 
 Additionally, he is affiliated with the Fraunhofer Institute for Integrated Circuits (IIS) in Nürnberg. 
  Joerg Robert is actively involved in international standardization efforts. 
 He currently serves as the secretary of the IEEE 802.15 and chair of vice-chair of several wireless standardization groups within IEEE 802.
\end{IEEEbiography}
\end{document}